\documentclass{article}
\usepackage{spconf}

\usepackage{comment}

\usepackage{amsmath}
\DeclareMathOperator{\Softmax}{Softmax}
\DeclareMathOperator{\RoPE}{RoPE} 
\DeclareMathOperator{\DINOHead}{DINO-Head} 
\DeclareMathOperator{\LogSoftmax}{LogSoftmax} 
\DeclareMathOperator{\detach}{detach}  
\DeclareMathOperator{\Outsv}{Outs_{v}}
\DeclareMathOperator{\Outsav}{Outs_{av}}  
\DeclareMathOperator{\LossDino}{Loss_{DINO}}

\usepackage{cite}
\usepackage{amsmath,amssymb,amsfonts}
\usepackage{algorithmic}
\usepackage{graphicx}
\usepackage{rotating}
\usepackage{textcomp}
\usepackage{booktabs}
\usepackage{xcolor}
\usepackage{hyperref}
\hypersetup{
	colorlinks=true,
	linkcolor=blue,
	filecolor=magenta,      
	urlcolor=blue,
	pdfpagemode=FullScreen,
}
\usepackage{pifont}
\newcommand{\cmark}{\ding{51}}%
\newcommand{\xmark}{\ding{55}}%

\usepackage[most]{tcolorbox}
\newtcolorbox{promptbox}[1][]{
	colback=gray!5!white,
	colframe=blue!75!black,
	title={\textbf{Prompt:}},
	fonttitle=\bfseries\sffamily,
	coltitle=white,
	arc=3mm,
	sharp corners=south,
	boxrule=0.5mm,
	enhanced,
	fontupper=\scriptsize\ttfamily\linespread{0.85}\selectfont, 
	before upper={\obeylines}, 
	parskip=0pt,
	#1
}

\title{Active Speaker Detection in Crowded Collaborative Classroom Environments}
\name{Sebastian Janampa$^{1}$, Wenjing Shi$^{1}$, Sylvia Celedon-Pattichis$^{2}$, Marios Pattichis$^{1}$}

\address{$^{1}$   Image and Video Processing and Communications Lab,
Department of Electrical and Computer Engineering, \\
School of Engineering, The University of New Mexico, \\
Albuquerque, NM 87131-0001, USA \\
\textit{Emails: sebasjr1966@unm.edu, ntswj1@gmail.com, pattichi@unm.edu} \\
$^{2}$ Department of Curriculum and Instruction, College of Education, \\
The University of Texas at Austin, Austin, TX 78712, USA}

\begin{document}
\maketitle

\begin{abstract}
Active speaker detection (ASD) is extremely challenging in
real-life collaborative classroom environments. In collaborative classroom environments, students are arranged into 4 to 5
small groups of 3-5 students, who interact within their group.
The classroom setup generates significant crosstalk that is not
present in current ASD datasets. In this paper, we develop a
new real-life classroom dataset for testing the performance of
ASD models for cases with significant crosstalk from 20-25
speakers and face occlusions.

We also introduce a new lightweight model, LRX-ASD,
with significantly fewer parameters and requiring significantly lower computational resources than current ASD
methods. We show that our proposed method performs similarly to state-of-the art models on existing datasets, while
outperforming all other methods on our real-life classroom
dataset. Code available at \url{https://github.com/SebastianJanampa/LRX-ASD}
\end{abstract}
\section{Introduction}\label{sec:intro}
Despite recent progress, there are still no open datasets for speaker detection that exhibit the complexities of real-life classrooms. In what follows, we provide a review of existing datasets and summarize the contributions of the current paper.

Recent ASD models are typically trained on the AVA-ActiveSpeaker Dataset. Earlier models achieved good results but relied on 2D-pretrained backbones, which are better suited for images than videos. Light-ASD \cite{lightasd} and LR-ASD \cite{lrasd}
provided faster models by reducing the trainable parameters by $23\times$ and removing the need for pretraining. Notably, their results show that strong pretrained backbones do not always help ASD. One reason may be that ASD models rarely need full video frames, just faces, and sometimes bodies. As a result, feature extraction can focus on speaker candidates, ignoring other parts. 
%Additionally, papers show that bi-directional GRUs outperform TalkNet's transformer detector \cite{talknet}. However, we demonstrate that adding positional encodings and TalkNet outputs to the transformer-based detector can greatly improve performance.

%We next summarize the performance of existing ASD models. The majority of them are trained on the AVA-ActiveSpeaker dataset, achieving an impressive over 90\% precision on the test set. Robustness is then measured on the Columbia dataset, where models achieve an F1 score of about 0.8.
%In the Columbia dataset, each speaker speaks into their own microphone. Furthermore, the camera focuses on the speakers, with minimal facial occlusion (see \cref{fig:intro_data}c). Clearly, these characteristics highlight the need for a more robust test set that includes significant cross-talk, strong occlusions, and shared microphones. 

Our paper makes four primary contributions.
First, we introduce a challenging ASD dataset with significant cross-talk from 20-25 speakers. Most speakers are not visible. Second, for processing long classroom videos, we introduce a light-weight model: LRX-ASD, with significantly fewer parameters than Light-ASD or LR-ASD.
Third, we improve the training pipeline. We enable faster training with larger batch sizes using less than 12 GB of memory. Fourth, we enhance ASD video feature extraction by incorporating DINO loss into the training. Audio-visual features serve as the teacher and train visual features in a student role.

%The figure compares datasets for ASD. Our dataset contains videos with significant cross-talk from 20-25 students across multiple groups. Most speakers are not visible, and those who are are often substantially occluded. Audio is recorded with a single microphone per group, unlike at Columbia, where each speaker has their own microphone. This setup introduces unique detection challenges not present in the other datasets. 

\section{Background}
\label{sec:background}
The majority of recent ASD models are based on  
   the AVA-ActiveSpeaker dataset \cite{ava_dataset}.
While these earlier models achieved high performance on the AVA-ActiveSpeaker
     dataset, they do not capture the complexities of real-life collaborative 
     classroom videos.     
The AVA-ActiveSpeaker dataset is based on Hollywood movies, 
   with diversity in language, demographics, and recording conditions.
In contrast, the WASD \cite{wasd_dataset} dataset introduces face occlusion, 
   cross-talking, and surveillance settings, thereby increasing the difficulty of speaker detection. While occlusion and cross-talk are experienced in podcast videos, they only partially capture real-world complexities. Notably, the surveillance settings in WASD more closely mimic authentic environments, with unusual camera angles and low-quality audio. Beyond these challenges, our real-life classroom videos are characterized by significantly larger amounts of crosstalk, larger speakers populations, 
stronger diversity in camera angles, and occlusions.
As we will see in the results, none of the models achieves an F1 score above 0.50 on any of the videos.

% ??? Refer to \cref{tab:datasets} ???

\section{Methodology}
\label{sec:methodology}
\subsection{Classroom video dataset (CLASD)}
\begin{comment}
\begin{table*}[!t]
	\centering
	% \resizebox{\columnwidth}{!}{
		\begin{tabular}{lcccccc}
			\toprule
			Dataset & \# Faces & Video & FPS   & Multiple & Total\\
			& (M) & Length (s) & Variability  & Groups &Hours\\
			\midrule
			Columbia \cite{columbia_dataset} & 0.2 & - & No & No & 1.5  \\
		        AVA \cite{ava_dataset} & 3.7 & $\leq 10$ & Yes   & No & 37.9 \\
			WASD \cite{wasd_dataset} & 7.4 & $\sim 28$     & Yes & No & 30.0\\
			CLASD (ours) & 1.8 & $\sim50$ & Yes  & Yes & 2.5\\
			\bottomrule
		\end{tabular}
		% }
	\caption{\label{tab:datasets} Comparison for ASD datasets.}
\end{table*}
\end{comment}

\begin{figure*}[!t]
	\centering
	\begin{tabular}{c}
		\includegraphics[width=0.7\textwidth]{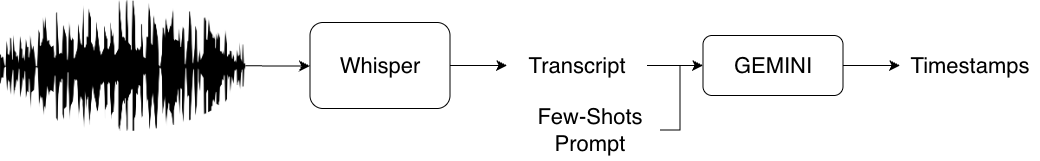}\\
		a) Selection of interesting video segments \\
		\includegraphics[width=0.7\textwidth]{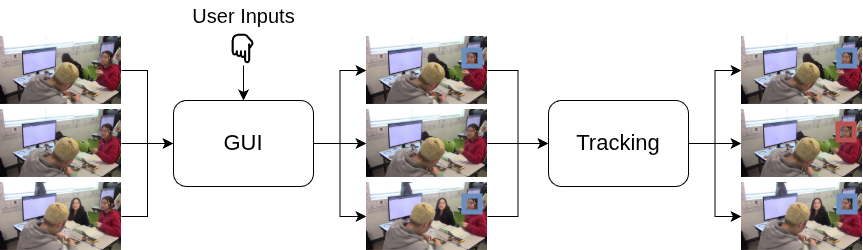}\\
		b) Active speaker labelling\\
		\includegraphics[width=0.7\textwidth]{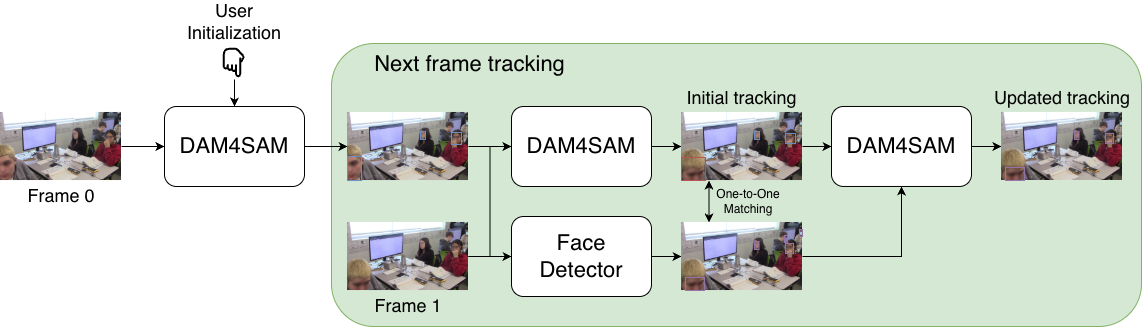}\\
		c) Student tracking
	\end{tabular}
	\caption{Dataset construction. Top: Whisper \cite{whisper} transcribes audio; an LLM identifies key moments and timestamps. Middle: A GUI is used for annotating
	speakers with bounding boxes. Users provide start and end frame boxes;
	a tracking method generates ground truth for intermediate frames.
	 Bottom: Our semi-automated tracking pipeline uses user-provided initial bounding boxes, tracked by DAM4SAM \cite{dam4sam}. A face detector atop DAM4SAM and human annotation are used to provide ground truth for hard occlusion cases.}
	\label{fig:data_pipeline}
\end{figure*}

Fig. \ref{fig:data_pipeline} summarizes the steps for creating our dataset.
It consists of three steps: 
   \textit{1)} selection of interesting video segments, 
   \textit{2)} labeling speakers at frame-level resolution, and 
   \textit{3)} detecting and tracking all people of interest across the video sequences. 
Overall, we apply this process to four different classroom settings to
    generate 2.5 hours of ground truth with 1.8 million faces 
    with 50-second video segments.

First, we select interesting video segments.
To extract video segments of interest, we use Faster-Whisper\footnote{https://github.com/SYSTRAN/faster-whisper} 
    (a C-based Whisper \cite{whisper}  implementation to generate audio transcriptions with their respective video timestamps). 
Then, we use a large language model (LLM) with a few-shot learning to identify the moments of interest. 
For the LLM, we choose GEMINI \cite{gemini} and its free API. We used the LLM with few-shot learning to identify moments of student engagement.

Second, we perform active speaker labelling.
The first and last frames of the selected video segments are manually annotated.
We then apply a tracking method described in \cite{tracker_step2} to generate bounding boxes for the remaining frames. 

Third, we apply student tracking.
In the final step, we provide ground-truth tracking for all students, not just the active speakers. 
Initially, we provide bounding boxes for all students in the first frame of the video. DAM4SAM generates initial tracking results based on the bounding boxes
of the first frame. For this step, we use DAM4SAM for tracking (not for segmentation).
We use RF-DETR-Nano \cite{rfdetr}, fine-tuned on the WiderFace dataset \cite{widerface}, to provide precise bounding boxes for each student's face. 

As shown in Fig. \ref{fig:data_pipeline}(c), for each frame, we use DAM4SAM to get a coarse bounding box with its respective ID label. In parallel, RF-DETR processes the same frame and produces refined bounding boxes, but without label IDs. Then, a one-to-one matching using IoU and L1 loss between the bounding boxes aligns the DAM4SAM outputs with the RF-DETR outputs. Next, the refined bounding boxes, now labeled with IDs, are passed to DAM4SAM to produce the final tracking results.

\begin{figure*}[t]
\centering
\includegraphics[width=\textwidth]{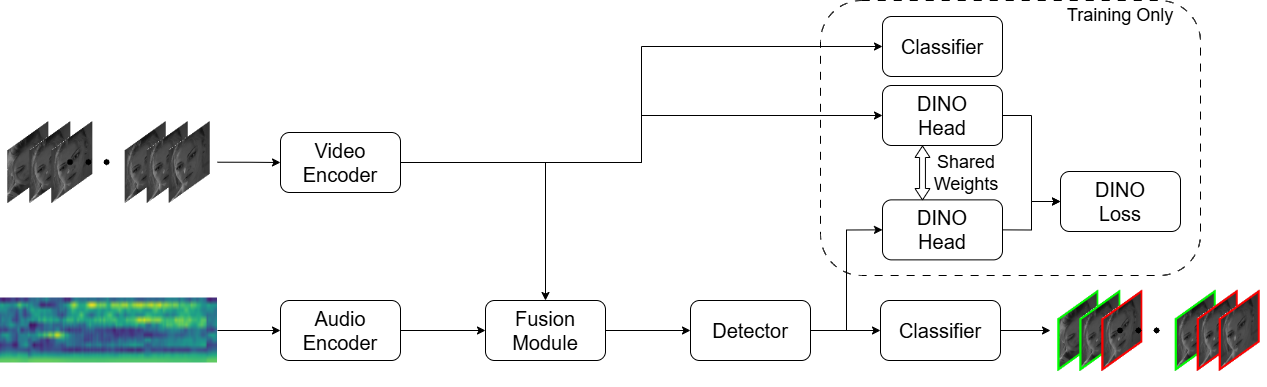}
\caption{ Architecture overview of LRX-ASD. 
LRX-ASD processes audio and video information independently in each encoder. Then, a fusion module concatenates the audio and video features, followed by a linear layer. The detector, consisting of a single transformer layer, receives the fused features and promotes the temporal 	
%LRX-ASD includes both video and audio encoders that are combined in the fusion model ??? how ???. 
%The fused model output uses a single-layer transformer to process the 
%audio features over time ??? how is this done over time? Also, where is the video? ???
%The classifier consists of a single linear layer followed by a softmax to determine whether a candidate is speaking. Note that our assumption here is that we only have one student speaker in our current group, while significant cross-talk will be due to additional speakers in the background who are not visible.
%The system also includes a student-teacher module based on DINO heads for
%training the video encoder.
}
	\label{fig: model}
\end{figure*}

\subsection{LRX-ASD}
We provide a system diagram for LRX-ASD in Fig. \ref{fig: model}.
The system receives a cropped video segment of each candidate's face, tracked over time, along with the audio (with crosstalk) from the entire frame.
Initially, the audio and video inputs are separately processed using encoders
         implemented using low-parameter convolutional neural networks (CNNs).
A fusion model combines audio and video features.
        
Next, a transformer-based detector is used to process the audio-video features. 
Since transformer models lack a temporal inductive bias, we use RoPE 1D embeddings as positional embeddings. Later, a linear classifier determines whether the speaker candidate is speaking. During training, LRX-ASD uses a video classifier and a DINO head to provide extra supervision to the video encoder. We add extra supervision to the video encoder, rather than the audio, because video provides much richer information about the speaker (e.g., two different video inputs can have the same audio input, but only one shows a person talking).

\subsubsection{Encoders}
We use sequential encoders to process the video and audio independently. To reduce the number of parameters, we apply depthwise convolution to the layers with the largest kernel sizes and regular convolution to the layer with the smallest kernel size. Additionally, we remove bias terms from all convolutional layers. We use ReLU and batch normalization for each convolutional layer.

\subsection{Fusion module}
Given the encoders' outputs, the fusion module combines the audio and video information as given by
\begin{equation}
	F_{raw\_av} = W_F \cdot \mathrm{concat}(F_v, F_a)
\end{equation}
where $F_{raw\_av}, F_v,\text{ and}, F_a$ are the audio-visual, only-visual and only-audio features. The $\mathrm{concat}$ operator concatenates the features across the channel dimension. The linear layer $W_F$ is used to resize $F_{raw\_av}, F_v, F_a$ to the same size of 
    ${B\times T \times C}$, where $B$, $T$ and $C$ refer to
    the batch size, the number of frames and number of channels, respectively. 

\subsubsection{Transformer decoder}
For our transformer, we add RoPE \cite{rope} to add positional encodings 
      to the queries $Q$ and keys  $K$. 
The decoder is given by
\begin{equation}
F_{av}  = \Softmax((Q + \RoPE) (K + \RoPE)^T / \sqrt{d}) \cdot V
\end{equation}
where $F_{av}$ is the output vector, $Q, K \text{ and }V$ are linear projections of input $F_{raw\_av}$, and $d$ is the dimension of the transformer. Note that we do not apply any masking. 

\subsubsection{DINO loss}
We introduce the DINO \cite{dino} loss into the framework to enable the video encoder 
to learn from the fused audio-visual features. Our approach is different from the standard
use of binary cross-entropy used to train audio-only and video-only encoders
in ASD models. Instead, we expect that the video encoder will benefit from
training on the fused audio-visual features.

The learning process is implemented using a DINO-Teacher head to train
a DINO-Student as shown in Fig. \ref{fig: model}.
Let $F_v$ denote the video encoder output.
Let $F_{av}$ denote the fused audio-visual output. 
We process $F_v$ and $F_{av}$ through separate DINO heads that use
      shared weights to compute $F'_{v}$ and $F'_{av}$ as given by:
\begin{align*}
     F'_{v}       &= \DINOHead(F_v), \quad \text{and}   \\
     F'_{av}     &= \DINOHead(F_{av}).
\end{align*}          
Here, the DINO heads are implemented as a sequence of three linear layers.

For training, we define the Loss function using
\begin{equation*}
    \LossDino =  \Outsv \cdot \detach(\Outsav)
\end{equation*} 
where $\Outsv$ and $\Outsav$ are calculated from
   the video and audio-visual outputs as given by
\begin{align*}
   \Outsv      &= \LogSoftmax(F'_{v} / t_v), \\
   \Outsav    &= \Softmax((F'_{av} - C) / t_{av}),\\
\end{align*}  
  where
  $t_v$, $t_{av}$, and $C$ denote training parameters,
  and $\detach(\Outsav)$ is used to signify that the loss function will
  not be used to train any parameters along the audio-visual path.

We set the temperature parameters using $t_v = 0.1$, $t_{av} = 0.04$. 
The vector $C$ is initialized to zero and updated after each iteration using
	$C = m \cdot C + (1-m) \cdot \Outsav$
where $m$ is a fixed momentum coefficient set to 0.9 as discussed in \cite{dino}.

\subsection{Training pipeline}\label{subsec:training_pipeline}
For training, we resize each video to a fixed height of $H=112$ pixels
       and a width of $W=112$ pixels.
We also convert the color video to grayscale.
Let $B$ denote the number of videos to use in each batch.
Furthermore, let $F$ denote the approximate number of frames
      per video.
In order to train using $N$ frames, we adjust the number of videos
    so that $B\cdot F \approx N$.
Thus, the video input satisfies    
      $X_{\text{vid}}\in\mathbb{R}^{B\times F\times 1 \times H \times W}$.

 For the audio, we take the raw audio inputs, interpolate them to $4\times$ 
     the video length, and convert them to mel-spectrograms with a fixed number 
     of mel filters $M=13$. 
Thus, the audio input satisfies
     $X_{\text{aud}} \in \mathbb{R}^{B\times 1 \times 4F \times M}$.

During training, we maintain the correspondence between the audio
      and video features.     
We also automated mixed precision (AMP) with floating-point16 to 
      reduce memory usage by approximately 50\%.
As a result of reducing the memory requirements, we were 
      able to double the maximum number of frames per batch (from 2000 to 4000) 
      increase the learning rate from $1e^{-3}$ to $2e^{-3}$. 
To improve generalization, for weight training, we use an exponential 
      moving average (EMA) with a 1000-step linear warmup. 
During testing, we use the weights from the EMA-trained models.

\section{Results}\label{sec:results}
We report results on the AVA-ActiveSpeaker, Columbia, and our datasets.
All the models in the results are trained on the AVA-ActiveSpeaker dataset \cite{ava_dataset}.
For computational complexity, we report Multipy-Add Cumulation counting (MACs).
Based on the number of parameters, our model requires 11.8 GB versus $>$20 GB for all other models.

We report results on the AVA dataset in Table \ref{tab:ava_dataset}. 
LRX-ASD uses the smallest number of parameters and achieves the lowest computational 
   complexity (see MACs), while achieving competitive results. Compared to LR-ASD, the second smallest model, LRX-ASD uses 40\% fewer parameters and requires 55\% fewer MACs. 
Compared to LocoNet, the model with the best mAP, LRX-ASD has significantly less complex
     architecture, $68\times$ less parameters, $21\times$ fewer MACs, and 
     requires fewer resources to train.
Furthermore, as we shall demonstrate on our own dataset, our proposed  
    methodology is much better at generalizing to new datasets that it has not been trained on.

\begin{table}[!t]
	\centering
	\resizebox{0.98\columnwidth}{!}{
		\begin{tabular}{lccccc}
			\toprule
			Model  &  Single & Pre- &  Parameters & MACs & mAP  \\
			& Candidate & Training & (M) $\downarrow$ & (G) $\downarrow$ & (\%) $\uparrow$\\ 
			\midrule
			TalkNet \cite{talknet} & \cmark & \cmark & 15.74 & 1.53 & 92.3 \\
			LocoNet \cite{loconet} & \xmark & \cmark & 34.33 & 4.86 & \textbf{95.2}\\
			BIAS \cite{bias} & \xmark & \xmark & 31.6 & - & 92.4\\
			Light-ASD \cite{lightasd} & \cmark & \xmark & 1.02 & 0.63 & 94.1\\
			LR-ASD \cite{lrasd} & \cmark & \xmark & 0.84 & 0.51 & 94.5 \\
			LRX-ASD (ours) & \cmark & \xmark  & \textbf{0.50} & \textbf{0.23} & 93.8  \\
			\bottomrule
		\end{tabular}
	}
	\caption{Comparative results for the validation set of the AVA-Active-Speaker dataset \cite{ava_dataset}. \label{tab:ava_dataset}}
\end{table}

We provide results for the Columbia dataset in Table \ref{tab:columbia_dataset}. 
Our inference pipeline improved TalkNet from 60 (see \cite{talknet, lightasd, lrasd}) to
       a score of 84.9.
Our proposed method ranks second, between Light-ASD and LR-ASD, but still behind LR-ASD. 
Nevertheless, we note that LRX-ASD is significantly smaller and faster than LR-ASD,
       performing at about the same level (e.g., just 0.7\% drop compared to LR-ASD).

\begin{table}[!t]
	\centering
	\resizebox{0.98\columnwidth}{!}{
		\begin{tabular}{lcccccc}
			\toprule
			Model  &  Bell & Boll & Lieb & Long & Sick & Average \\
			\midrule
			TalkNet \cite{talknet} & 87.7 & 78.5 & 89.3 & 87.25 & 81.2 & 84.9\\
			Light-ASD \cite{lightasd} & 89.1 & 79.0 & 90.0 & 89.2 & 88.4 & 87.9\\
			LR-ASD \cite{lrasd} & \textbf{91.6} & \textbf{81.4} & 90.2 & \textbf{90.1} & \textbf{87.3} & \textbf{88.8} \\
			LRX-ASD (ours) &  90.3 & 80.2 & \textbf{91.3} & 89.4 & 87.0 & 88.2 \\
			\bottomrule
		\end{tabular}
	}
	\caption{Comparative results based on the F1 metric for out-of-distribution testing on the Columbia dataset \cite{columbia_dataset}. \label{tab:columbia_dataset}}
\end{table}

We evaluate the performance of models for our classroom dataset and report our findings in
Table \ref{tab:clasd_dataset}. Our approach outperforms all other methods on three out
of the four videos. For the remaining video, our approach gave slightly worse results than LR-ASD.
As noted earlier, LRX-ASD is significantly smaller and faster than LR-ASD.
We attribute our improved performance to the fact that we are using a transformer decoder.

\begin{table}[!t]
	\centering
	\resizebox{0.98\columnwidth}{!}{
		\begin{tabular}{lcccc}
			\toprule
			Model  &  Video1 & Video2 & Video3 & Video4\\
			\midrule
			TalkNet \cite{talknet} & 8.6 & 17.8 & 20.9 & 13.3 \\
			Light-ASD \cite{lightasd} & 26.3 & 33.1 & 36.0 & 29.9\\
			LR-ASD \cite{lrasd} &  36.0 & 39.7 & \textbf{47.2} & 38.4\\
			LRX-ASD (ours) &  \textbf{38.3} & \textbf{41.6} & 45.8 & \textbf{40.8}\\
%			\midrule
%			TalkNet$^\dagger$ \cite{talknet} & 16.9 & 25.9 & 31.6 & 20.5 \\
%			Light-ASD$^\dagger$ \cite{lightasd} & 36.0 & 45.8 & 51.7 & 41.2\\
			\bottomrule
		\end{tabular}
	}
	\caption{Comparative results based on the F1 metric for out-of-distribution testing on
	the CLASD dataset. \label{tab:clasd_dataset}}

\end{table}

\section{Conclusion}
\label{sec:conclusion}
In this paper, we introduce a new ASD dataset with significant crosstalk, challenging all existing models. We then introduce a new lightweight model (LRX-ASD) that outperformed all other models
on this challenging dataset while using significantly fewer parameters and being much faster.
Future work will focus on producing more accurate models and developing self-supervised methods
for training.

\section{Acknowledgment}
Some of the material presented on this website is based upon work supported by the National Science Foundation under Grant No. 1613637. and Grant No. 1949230. Any opinions, findings, and conclusions or recommendations expressed in this material are those of the authors and do not necessarily reflect the views of the National Science Foundation.

\bibliographystyle{IEEEbib}
\bibliography{strings,main}

\end{document}